\documentclass[sigplan,10pt,nonacm,pbalance=true]{acmart}
\setcopyright{none}
\renewcommand\footnotetextcopyrightpermission[1]{}

\newcommand{\pname}{Rill}
\newcommand{\lead}[1]{\par\noindent\textbf{#1.}\enspace}

\newcommand{\kib}{\,KiB}
\newcommand{\mib}{\,MiB}
\newcommand{\gib}{\,GiB}
\newcommand{\figdesc}[1]{\Description{#1}}
\newcommand{\tinytable}{\small\setlength{\tabcolsep}{3.0pt}\renewcommand{\arraystretch}{1.08}}

\title[Rill: Reclaiming Memory from Live Agent MicroVMs]{Rill: Reclaiming Memory from Live Agent MicroVMs}

\author{Xinkui Zhao}
\affiliation{%
  \institution{Zhejiang University}
  \city{Hangzhou}
  \country{China}
}
\email{zhaoxinkui@zju.edu.cn}

\author{Yifan Zhang}
\affiliation{%
  \institution{Zhejiang University}
  \city{Hangzhou}
  \country{China}
}
\email{12451018@zju.edu.cn}

\author{Ruixin Huang}
\affiliation{%
  \institution{Zhejiang University}
  \city{Hangzhou}
  \country{China}
}
\email{22651392@zju.edu.cn}

\begin{document}
\setlength{\emergencystretch}{2em}
\pagestyle{plain}

\begin{abstract}
Interactive AI agents frequently leave microVMs idle for seconds while waiting for a language model to choose the next action. At hundreds of concurrent microVMs per host, reclaiming memory during these waits without penalizing the next tool call is difficult: a tool boundary does not authorize discarding persistent desktop or browser state, and evicting a 2\mib{} huge page does not mean the next call will need all 512 subpages. We present \pname{}, a Linux host and guest--host memory manager for live agent microVMs. On the host, \pname{} combines per-VM tool activity with MGLRU page generations, maps verified zero snapshot extents for huge-page allocation, evicts intact huge pages with batched Arm TLB invalidations, packs cold compressed objects into 256\kib{} sequential SSD writes via compressed log writeback (CLW), and restores single 4\kib{} pages on demand under a unified pressure controller. Across the guest--host boundary, \pname{}'s layout-aware, no-split handoff groups per-invocation allocations to coalesce intact 2\mib{} blocks for native reporting and returns verified free subpages only in already-fragmented blocks. On a 384-CPU, 1\,TiB Arm server, \pname{} completed 720/768 OSWorld desktop trajectories without a failed step (vs.\ 0/768 on stock openEuler Linux 6.6; memory PSI 0.48\% vs.\ 45.2\%, zero stalls vs.\ 4.1\,M) and 751/768 WebArena browser trajectories (vs.\ 698/768; PSI 0.68\% vs.\ 29.0\%, shell p99 78.9\,s vs.\ 171.0\,s, zero timeouts or 502/504 errors). In controlled replays, guest handoff caused zero THP splits (94.6\% vs.\ 9.9\% WebArena THP under legacy ballooning) and cut tool time by 18.2\% on OSWorld and 25.1\% on WebArena; at 768 VMs, it lowered OSWorld waiting RSS by 3.3\% and CLW writes by 22.7\% while raising successor p99 (12.94 to 14.23\,s), whereas WebArena showed no handoff gain.
\end{abstract}

\maketitle

\section{Introduction}

An AI agent running inside a microVM alternates between short tool bursts and multi-second waits for language-model inference. While a browser or desktop VM waits for the next click, the host can immediately schedule another agent on the CPU, but reclaiming the waiting VM's memory is far harder: part of its resident state will be touched immediately on the next step, whereas the rest may remain cold or already freed inside the guest. In our WebArena traces, the median inter-action wait is 15.68 seconds; even 100\mib{} of avoidable residency per waiting VM ties up 75\gib{} across 768 VMs.

\begin{figure}[t]
\centering
\includegraphics[width=0.86\linewidth]{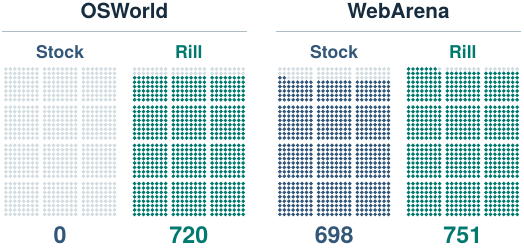}
\caption{Trajectories with every step valid (dark dots), out of 768 per run with THP enabled. Swap layouts differ (Table~\ref{tab:systems}).}
\figdesc{OSWorld: 0 clean trajectories on stock Linux versus 720 with Rill. WebArena: 698 on stock Linux versus 751 with Rill.}
\label{fig:outcomes}
\end{figure}

Figure~\ref{fig:outcomes} shows the failure mode at scale: keeping 768 desktop microVMs live on a 1\,TiB server, stock Linux completed every log yet finished \emph{zero} trajectories without a failed step, whereas \pname{} delivered 720 (and raised browser clean trajectories from 698 to 751). Even within the same host stack, the guest-side trade-off differs by workload: on OSWorld, returning free guest memory lowered waiting residency but raised next-action tail latency, while on WebArena it saved no waiting memory (Table~\ref{tab:handoff}). A tool boundary tells the system when to inspect for cold or free pages; it does not mean a browser or desktop is done using its memory.

Two mismatches complicate this decision. On the host, VM-level idle scores ignore cold pages inside active VMs and recently used pages inside idle browsers. Restoring an entire huge page on a single fault can move up to 512 times the demanded data. Inside the guest, native order-9 reporting cannot release free subpages that share a block with live state. A balloon can free some of these pages at the cost of splitting intact host huge pages or evicting cached data.

\pname{} resolves both mismatches by separating \emph{what signal identifies a candidate}, \emph{whether content must be preserved or can be safely discarded}, and \emph{at what granularity each layer operates}. This preprint summarizes four contributions:
\begin{itemize}
\item \textbf{Two-dimensional host victim selection (\S\ref{sec:rank}).} \pname{} intersects per-VM tool activity with per-node MGLRU anonymous generations via a four-class, 3:1 interleaved scheduler.
\item \textbf{Asymmetric granularity and CLW storage (\S\ref{sec:path}).} \pname{} maps verified zero snapshot extents for 2\mib{} anonymous THP faults, evicts intact huge pages in bulk with batched Arm ASID/VMID invalidations into 4\kib{}-indexed ZRAM slots, packs cold compressed objects into sequential 256\kib{} SSD writes with read-priority yielding (CLW), and restores single 4\kib{} pages on demand.
\item \textbf{Unified multi-tier pressure control (\S\ref{sec:control}).} Combining per-node velocity headroom with a four-state machine-wide controller and shared writeback deficit tickets lets a single fixed host configuration serve both desktop and browser workloads (Tables~\ref{tab:systems} and~\ref{tab:handoff}).
\item \textbf{Layout-aware, no-split guest handoff (\S\ref{sec:handoff}).} Rather than forcing 4\kib{} balloon inflation or cache drops, \pname{} groups per-invocation anonymous/CoW allocations in the guest buddy allocator so exited tools coalesce intact 2\mib{} blocks for native reporting, and restricts mixed-block subpage handoff strictly to already-fragmented host blocks, exposing its residency--latency trade-off (Table~\ref{tab:handoff}).
\end{itemize}

\section{Observations}
\label{sec:obs}

\lead{Waits are long, but not releases}
Table~\ref{tab:gaps} characterizes inter-action gaps across our two interactive replays. Over 94\% of desktop gaps and 68\% of browser gaps exceed 2.30 seconds, with medians of 15.7--23.0 seconds. Yet a tool return does not imply guest silence: a browser renderer or desktop compositor continues running across commands. Measuring nonnegative swap-balance decreases $\max(0,S_0-S_1)$ over the next call shows wide dispersion: many steps touch almost no swapped state, while the 95th percentile pulls back 5--47\mib{}. Thus, a tool boundary is a low-cost hint of where to inspect, never permission to drop contents.

\begin{table}[b]
\caption{Inter-action gaps across the two interactive workloads. The final column reports p50 / p95 of $\max(0,S_0-S_1)$ (MiB) over the next call, for gaps over 2.30\,s with nonzero initial swap.}
\label{tab:gaps}
\centering\tinytable
\begin{tabular*}{\linewidth}{@{\extracolsep{\fill}}lrrrr@{}}
\toprule
Workload & Gaps & Median (s) & Eligible & p50 / p95\\
\midrule
Desktop & 13,855 & 23.00 & 13,045 & 5.21 / 47.36\\
Browser & 10,470 & 15.68 & 7,151 & 0.039 / 5.16\\
\bottomrule
\end{tabular*}
\end{table}

\lead{Dense first writes vs.\ sparse demand returns}
Private file-backed snapshot mappings routinely fracture first writes into scattered 4\kib{} host copies. Inspecting 4\gib{} guest address ranges in single-VM probes, 92.8\% (desktop) and 95.4\% (browser) of resident private base pages belonged to fully populated 2\mib{} guest intervals, yet host THP coverage was only 35.9\% and 8.0\%. Reading both GUI base images showed that 1,971 of 2,048 aligned 2\mib{} intervals were entirely zero, accounting for 549/562 (desktop) and 473/484 (browser) of those full runtime intervals. Avoiding scattered copies on first write enables bulk 2\mib{} mapping and eviction, but dense initial writes do not imply that a future command will re-access all 512 subpages together.

\lead{Cross-layer accounting}
Reducing VMM resident bytes can shift occupancy into compressed DRAM; reducing logical swap-in can still alter which compressed objects reach SSD. We therefore track resident bytes, physical compressed occupancy, logical page movement, device traffic, and next-action tail latency separately.

\section{Design}
\label{sec:design}

\begin{figure*}[t]
\centering
\includegraphics[width=0.84\textwidth]{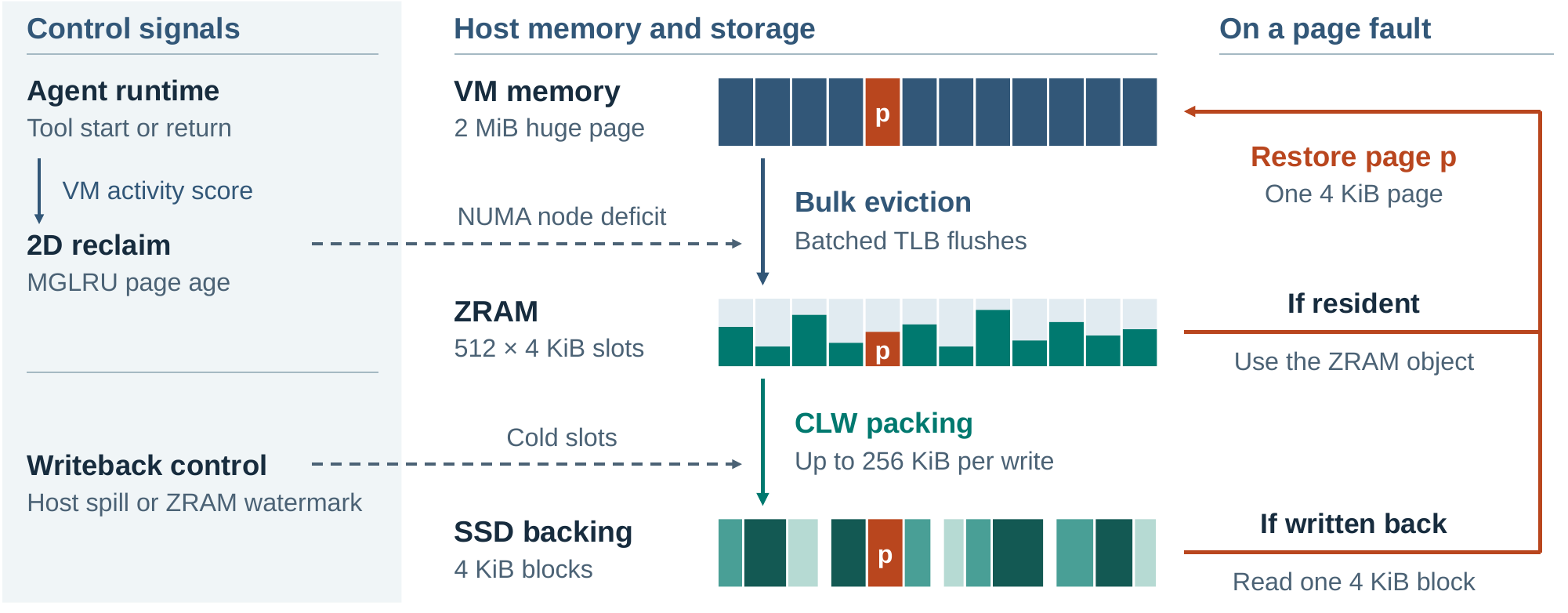}
\caption{\pname{} host architecture. Follow the 4\kib{} page $p$: after bulk 2\mib{} eviction to 4\kib{}-indexed ZRAM slots and optional 256\kib{} CLW writeback, a demand fault restores only $p$ from ZRAM or a single 4\kib{} SSD block without restoring its neighbors.}
\figdesc{Control plane combines VM activity scores, MGLRU page age, NUMA node deficit, and host/ZRAM writeback triggers. Data plane moves a 2 MiB huge page in bulk to ZRAM, packs cold objects into 4 KiB SSD blocks written in up to 256 KiB batches, and restores a single 4 KiB page on fault.}
\label{fig:architecture}
\end{figure*}

\pname{} splits memory reclamation across two cooperating layers (Figure~\ref{fig:architecture} and Table~\ref{tab:units}). The \emph{host preservation path} (\S\ref{sec:rank}--\S\ref{sec:path}) treats every live VM page as authoritative state that must be compressed or written back rather than discarded. The \emph{guest--host handoff path} (\S\ref{sec:handoff}) leverages guest allocator semantics to return genuinely freed memory without breaking intact host huge pages.

\begin{table}[t]
\caption{Units of work in \pname{}. Decoupling the unit of observation, eviction, storage, and restore avoids amplifying demand faults.}
\label{tab:units}
\centering\footnotesize\setlength{\tabcolsep}{2.4pt}\renewcommand{\arraystretch}{1.08}
\begin{tabular*}{\linewidth}{@{\extracolsep{\fill}}lll@{}}
\toprule
Operation & Unit & Purpose\\
\midrule
Rank VM & VM cgroup & Use tool activity\\
Select cold pages & LRU generation & Test page recency\\
Map zero snapshot & 2\mib{} interval & Enable THP faults\\
Invalidate TLB & ASID or VMID & Amortize shootdowns\\
Evict intact THP & 512 swap slots & Contiguous eviction\\
Compress & 4\kib{} page & Independent lookup\\
Write to SSD (CLW) & Up to 256\kib{} & Sequential packing\\
Read from SSD & 4\kib{} block & Bound demand I/O\\
Guest handoff & 2\mib{} / frag.\ subpages & Free without split\\
\bottomrule
\end{tabular*}
\end{table}

\subsection{Two-Dimensional Host Victim Selection}
\label{sec:rank}

At action entry, the runtime writes a signed score of $-1$ to the VM's host memcg; unannotated host services hold score $0$; on action return, the runtime writes a positive score $q \ge 1$ (with $q=1$ reserved for uncertain exits or post-reuse cooldown). Using the VM's smoothed idle gap $g$ (s), low-return streak $c$, smoothed swap-return fraction $r$, and decayed return volume $d$ (MiB), ordinary waiting scores follow
\begin{equation}
 q=\left\lfloor 1000\,
 \frac{(1+0.3c)\,\mathrm{clip}(g/6,0.5,2)}
 {(1+4r)^2(1+d/32)}\right\rfloor ,
 \label{eq:score}
\end{equation}
clamped to $[2, 2^{31}-1]$, using only past observations without predicting the next tool.

Per NUMA node, \pname{} checks each candidate memcg's oldest MGLRU anonymous generation against an 8-second age threshold (or a full generation ring), ensuring the eligibility estimate and scan target the exact same sequence number. Background workers draw from a four-class priority schedule: (1)~\emph{Waiting, cold} ($q>0$, eligible old generation, ordered by $q$); (2)~\emph{Active or neutral, cold} ($q\le 0$, strictly via the old-generation path so foreground allocations stay protected while stale build buffers can still be reclaimed); (3)~\emph{Age and reconsider} (advance generations when the 4-second aging interval allows); and (4)~\emph{Score fallback} (when cold work is exhausted and in-flight cold batches drain, relax age gating for waiting VMs after a 2.5-second grace period). To prevent starvation of active cold tails, \pname{} interleaves up to three Class-1 entries per Class-2 entry and tracks in-flight and no-progress entries per node without redundant full scans.

\subsection{Unified Multi-Tier Pressure Control}
\label{sec:control}

\lead{Per-node headroom}
Each NUMA node maintains watermarks $(L_n, H_n)$ and managed memory $M_n$. Given smoothed free-memory decline $v_n$ (pages/s), \pname{} adds a velocity cushion $B_n=\min\{8\max(0,v_n), 0.15M_n\}$ above $H_n$ (when significant relative to $H_n-L_n$). Falling below $H_n+B_n$ wakes background reclaim; below $L_n$, up to 8 workers per node reclaim in parallel up to 64\mib{} per slice, while Linux direct reclaim and \texttt{kswapd} remain intact as fallbacks.

\lead{Global pressure FSM and shared deficit}
Because ZRAM competes for the same host DRAM it frees, a global controller samples aggregate free pages $F$ every 200\,ms, maintains a signed velocity $u_t=0.75u_{t-1}+0.25(F_t-F_{t-1})/\Delta t$, and forms an 8-second forecast $\widehat{F}$ against aggregate watermarks $(m,L,H)$:
\begin{itemize}
\item \textbf{Normal / Pressure:} Below $H$ (or $\widehat{F}<L$) signals warning only, authorizing neither proactive file trim nor global SSD writes.
\item \textbf{Spill:} Triggered after 3 consecutive samples with $(\widehat{F}<m \land F<L)$ or $F<(m+L)/2$. It allocates a single shared writeback deficit $\max(0,L-\widehat{F})$.
\item \textbf{Emergency:} Below $m+(L-m)/4$, it bypasses confirmation and may relax cold-object age protection until $F$ recovers to $(m+L)/2$.
\end{itemize}
Independently, each ZRAM device triggers local capacity writeback at 28\gib{} physical occupancy (exit $<27$\gib{}; high/hard/limit at 34/38/42\gib{}). To prevent 8 devices from multiplying a single shortfall by 8$\times$, pressure-driven batches reserve tickets against the shared deficit before packing, move charges to in-flight upon submission, and settle unused credit upon completion.

\lead{Guarded host file-cache trim}
Unconditional proactive file trimming destroys warm shared file caches when compressed memory is sufficient. \pname{} enables an extra unmapped clean-file pass (with \texttt{may\_unmap=0} and \texttt{may\_swap=0}) only when a node deficit coincides with global Spill, Emergency, or device capacity pressure, preserving at least $M_n/32$ per node and capping each pass at 64\mib{}. If subsequent node file refaults exceed half the prior trim, the node enters a cooldown brake.

\subsection{Asymmetric Bulk Eviction and CLW Storage}
\label{sec:path}

\lead{Snapshot mapping and bulk eviction}
\pname{} aligns private block mappings to 2\mib{} boundaries and maps verified all-zero 2\mib{} extents of immutable snapshots as demand-zero anonymous memory (using a 256\,B cached bitmap per 4\gib{} image), letting first writes take native 2\mib{} THP faults while non-zero extents keep standard copy semantics. During eviction, \pname{} batches Arm TLB invalidations by host ASID and KVM VMID to amortize shootdowns, and binds 512-slot swap clusters to memcg identities so intact 2\mib{} THPs evict contiguously without 4\kib{} fragmentation.

\lead{Compressed log writeback (CLW) and 4\kib{} demand restore}
Each evicted 4\kib{} page is LZ4-compressed and indexed independently in ZRAM. When writeback triggers, CLW scans cold slots and packs complementary compressed object sizes into 4\kib{} storage blocks without crossing block boundaries, issuing contiguous writes of up to 64 blocks (256\kib{}). The in-memory compressed object remains authoritative until completion confirms the slot generation has not changed, preventing stale publication under concurrent reuse or faults. The 8 ZRAM devices share 2 physical SSDs; CLW round-robins across devices per disk with at most 2 concurrent background writes per disk, deferring writes for 50\,ms whenever foreground reads or $>4$\,ms slow reads occur. On a fault, \pname{} disables custom large-page swap-in and reconstructs only the requested 4\kib{} object from ZRAM or its single 4\kib{} SSD block, breaking bulk eviction from bulk return.

\subsection{Layout-Aware, No-Split Guest Handoff}
\label{sec:handoff}

Host reclamation preserves content, so freed short-lived guest pages remain compressed or resident unless returned by the guest. Legacy balloons recover those pages by flushing guest page caches and inflating 4\kib{} ranges, which shatters intact host 2\mib{} THPs and degrades long-lived GUI workloads. \pname{} uses a single workload-agnostic guest handoff policy across all workloads:
\begin{enumerate}
\item \textbf{Invocation-grouped placement.} Private anonymous and CoW 4\kib{} allocations tagged with an active tool invocation preferentially draw from tail-placed blocks in the guest movable buddy lists, while ordinary allocations draw from the head and may borrow under low watermarks (reverting fully to native allocation under guest pressure). Tagged pages bypass shared per-CPU caches on free to coalesce rapidly in the buddy allocator.
\item \textbf{Whole-block return first.} When the last tool root exits and the VM stays idle for $\sim$2\,s, the guest drains per-CPU free lists so full 2\mib{} blocks coalesce and return via native virtio reporting.
\item \textbf{No-split mixed-block handoff.} If the VM stays idle past 2.30\,s, the guest exposes candidate free subpages (and verified clean unmapped read-only file pages) in mixed blocks, capped at 64\mib{} per window. The host selector inspects physical backing and \emph{skips every 2\mib{} region backed by an intact host THP}, selecting only subpages within already-fragmented blocks. The guest re-verifies status under lock, isolates the ranges, and hands them off via virtio reporting. Host hints never authorize unilateral discards.
\end{enumerate}

\section{Evaluation}
\label{sec:eval}

\subsection{Platform and Methodology}

\lead{Platform}
We evaluate \pname{} with AENV and Firecracker v1.15.1-patch-v1~\cite{firecracker} on a Kunpeng 950 server with 384 Arm CPUs across 4 NUMA nodes and 1\,TiB of DRAM. The host runs an openEuler 24.03 SP3 kernel (Linux 6.6-based) with remote NUMA memory disabled; microVMs run Linux 6.1.175 guests with 4\gib{} memory images and snapshot dirty tracking disabled. Host THP is globally enabled (2\mib{} inherited, 64\kib{} disabled). For storage, 6 SATA SSDs back the data volume, and 2 additional SATA SSDs each provide 4$\times$110\gib{} regions (880\gib{} total) as CLW backing storage; one of these two disks also hosts the root volume. We configure 8 LZ4 ZRAM devices exposing 128\gib{} of logical swap each (1\,TiB total). All disks use \texttt{mq-deadline}. Main host runs fix \texttt{vm.swappiness=150}, \texttt{watermark\_scale\_factor=300}, \texttt{page-cluster=1}, \texttt{min\_free\_kbytes} to 2\gib{}, and MGLRU mask \texttt{0x7}.

\lead{Workloads and metrics}
We replay recorded trajectories from OSWorld~\cite{osworld} and WebArena~\cite{webarena} (Table~\ref{tab:loads}) at unit delay scale with live VMs (no VM pausing; a second host serves 8 WebArena site shards). \emph{Active span} runs from earliest command start to latest command end (excluding fleet creation). A \emph{valid step} has no timeout (300\,s cap), exception, or nonzero exit; a \emph{clean trajectory} has only valid steps (not benchmark solve rates). Shell p99 covers timed commands, with timeouts reported separately. Our full deployment runs the unified \pname{} host kernel and guest--host handoff with legacy ballooning disabled on both workloads. We reuse these runs for the guest-policy comparison in \S\ref{sec:eval_handoff}.

\begin{table}[t]
\caption{Main workload configurations.}
\label{tab:loads}
\centering\tinytable
\begin{tabular*}{\linewidth}{@{\extracolsep{\fill}}lrrrr@{}}
\toprule
Workload & Traces & Replicas & VMs & Actions\\
\midrule
OSWorld (desktop) & 18 & 42--43 & 768 & 14,623\\
WebArena (browser) & 28 & 27--28 & 768 & 11,238\\
\bottomrule
\end{tabular*}
\end{table}

\begin{table*}[t]
\caption{Whole-system deployments (768 VMs). Stock runs openEuler Linux 6.6 (8$\times$76\gib{} ZRAM + 880\gib{} SSD swap, default backlogs); \pname{} uses one fixed host configuration (8$\times$128\gib{} ZRAM + 880\gib{} CLW backing). Active and p99 (s) use available timestamps; PSI is active memory PSI (some). ZRAM shows observed peak / mean (GiB); ``--'' omits stock means lacking uniform full-span sampling.}
\label{tab:systems}
\centering\footnotesize\setlength{\tabcolsep}{2.4pt}
\begin{tabular*}{\linewidth}{@{\extracolsep{\fill}}llrrrrrrrrr@{}}
\toprule
Workload (VMs) & System & Clean & Valid steps & Active & Shell p99 & Timeouts & 502 / 504 & PSI (\%) & Stalls & ZRAM peak / mean\\
\midrule
OSWorld (768) & Stock (THP) & 0 & 5,766 & 8,814.2 & 226.42 & 1,486 & 5,166 / 389 & 45.203 & 4,121,738 & 317.3 / --\\
 & Stock (4K) & 0 & 5,291 & 8,330.8 & 234.30 & 1,712 & 5,393 / 351 & 43.847 & 4,175,922 & 317.7 / --\\
 & \pname{} & \textbf{720} & \textbf{14,575} & \textbf{938.6} & \textbf{17.27} & \textbf{39} & \textbf{0 / 0} & \textbf{0.479} & \textbf{0} & 272.1 / 249.1\\
\midrule
WebArena (768) & Stock (THP) & 698 & 11,041 & 630.0 & 171.03 & 0 & 118 / 18 & 29.015 & 801,668 & 141.7 / --\\
 & \pname{} & \textbf{751} & \textbf{11,216} & \textbf{527.7} & \textbf{78.90} & 0 & \textbf{0 / 0} & \textbf{0.683} & \textbf{420} & 106.9 / 79.0\\
\bottomrule
\end{tabular*}
\end{table*}

\subsection{Whole-System Resilience and Unified Host Control}
\label{sec:eval_sys}

\lead{Comparison against stock Linux}
Table~\ref{tab:systems} compares \pname{} (under one fixed host configuration on the same boot) with stock openEuler Linux 6.6 at 768 live VMs (3\,TiB of configured guest memory on a 1\,TiB host). On OSWorld, both stock THP and stock 4K hit the 100 hung-task cap, completed only 36--39\% of steps cleanly (zero clean trajectories), suffered 43.8--45.2\% memory PSI and $>4.1$\,M allocation stalls, and exceeded 317\gib{} of observed physical ZRAM while lacking end timestamps on 6,996 and 7,377 steps. \pname{} completed 14,575/14,623 valid steps (720 clean, 39 timeouts), held active memory PSI to 0.479\% with zero allocation stalls, zero 502/504 errors, and 17.27\,s shell p99. On WebArena, \pname{} raised clean trajectories from 698 to 751 (11,216/11,238 valid, zero timeouts), eliminated all 136 HTTP 502/504 responses, cut stalls from 801,668 to 420, reduced memory PSI by 42$\times$ (29.02\% to 0.68\%), lowered shell p99 from 171.03 to 78.90\,s, and used 34.8\gib{} less peak ZRAM. Because stock and \pname{} differ in swap layout (608\gib{} ZRAM + 880\gib{} independent SSD swap vs.\ 1,024\gib{} ZRAM backed by 880\gib{} CLW) and socket backlog defaults (4,096/4,096/1,000 vs.\ 65,535/65,535/16,384), Table~\ref{tab:systems} measures full deployments rather than equal-budget single mechanisms.

\lead{Unified host adaptation}
Under identical host settings at the same 768-VM fleet size, \pname{} adapted to sharply different memory regimes (Tables~\ref{tab:systems} and~\ref{tab:handoff}): OSWorld held 272.1\gib{} peak (249.1\gib{} mean) physical ZRAM and wrote 83.84\gib{} to CLW devices, whereas WebArena held 106.9\gib{} peak (79.0\gib{} mean) ZRAM and wrote only 4.76\gib{}—a 17.6$\times$ difference in SSD offload without changing any host parameter.

\subsection{Layout-Aware, No-Split Guest Handoff}
\label{sec:eval_handoff}

\begin{table*}[t]
\caption{Native reporting vs.\ \pname{} guest handoff on the same host stack. Wait RSS and End THP are time-weighted anonymous RSS and wait-end huge-page backing in MiB/VM. Only Next p99 is restricted to successors successful in both runs.}
\label{tab:handoff}
\centering\small\setlength{\tabcolsep}{3pt}
\begin{tabular*}{\linewidth}{@{\extracolsep{\fill}}llrrrrrr@{}}
\toprule
Workload (VMs) & Guest policy & Wait RSS & End THP & Next p99 (s) & Active (s) & Timeouts & CLW R/W (GiB)\\
\midrule
OSWorld (768) & Native reporting & 866.24 & 670.56 & 12.935 & 930.8 & 56 & 48.83 / 108.51\\
 & \pname{} handoff & 837.60 & 653.48 & 14.225 & 938.6 & 39 & 39.85 / 83.84\\
\midrule
WebArena (768) & Native reporting & 1,117.81 & 1,026.18 & 32.103 & 501.9 & 0 & 0.00 / 0.00\\
 & \pname{} handoff & 1,123.23 & 1,005.25 & 33.408 & 527.7 & 0 & 5.42 / 4.76\\
\bottomrule
\end{tabular*}
\end{table*}

At fleet scale, we isolate \pname{}'s guest handoff against native whole-block reporting on the same guest snapshot and host stack for each workload. Native reporting disables invocation grouping and mixed-block handoff; it is a guest-policy control, not stock Linux. We test legacy ballooning only in the separate small-scale experiment below.

\lead{Controlled THP preservation}
In matched 3-round isolated snapshot replays across OSWorld and WebArena, forcing a legacy balloon caused 844 confirmed partial THP splits (819 on WebArena, 25 on OSWorld), collapsing WebArena's intact physical THP share from 94.86\% to \textbf{9.89\%}. Under the exact same policy, \pname{}'s guest handoff caused \textbf{zero} new THP splits across both workloads, preserved \textbf{94.60\%} intact THP coverage on WebArena, cut OSWorld waiting residency relative to native reporting by 8.57\% (56.84\mib/VM), and reduced successor tool execution time relative to the legacy balloon by \textbf{18.20\%} on OSWorld ($-55.5$\mib{} virtual disk reads) and \textbf{25.05\%} on WebArena ($-13.6$\mib{} reads).

\lead{Full-scale fleet evaluation}
We matched waits longer than 2.30\,s by VM, trace, action, and recorded gap, integrating anonymous RSS samples within each wait and weighting by recorded duration. For OSWorld and WebArena respectively, we matched 13,045 and 7,151 waits; 13,045 and 7,111 had a successful next action in both runs. Restricting Next p99 to common successes keeps latency comparable while Table~\ref{tab:handoff} also reports all timeouts.

OSWorld traded lower residency for a slower tail: waiting RSS fell by 28.64\mib/VM (3.3\%), CLW writes fell by 22.7\% (108.51 to 83.84\gib{}), CLW reads fell by 18.4\%, and timeouts dropped from 56 to 39, while successor p99 rose from 12.935 to 14.225\,s. On WebArena, waiting RSS rose by 5.42\mib/VM (0.5\%), successor p99 rose by 1.305\,s, and active span increased by 25.8\,s, although clean trajectories rose from 744 to 751 with zero timeouts. WebArena thus shows no residency or latency gain from handoff.

\section{Related Work and Limitations}
\label{sec:related}

\lead{Agent microVM memory management}
Tide~\cite{tide} isolates harness and ephemeral tool memory in separate guest CMA arenas with explicit discard/page-out; \pname{} operates without exclusive arenas or discard authority, using borrowable buddy grouping without hard reservations. TenonAgent~\cite{tenon} manages residency via admission gating and materialization; \pname{} keeps VMs live without gating execution. Ambar~\cite{ambar} predicts idle durations, AgentZip~\cite{agentzip} uses cross-sandbox compression/prefetching, and Mooring~\cite{mooring} tiers idle VMs onto CXL; \pname{} targets block-backed SATA without idle prediction or cross-VM deduplication. HyperAlloc~\cite{hyperalloc} and Blowfish~\cite{blowfish} share page metadata across virtualization boundaries; \pname{} specifically enforces host THP preservation on mixed blocks.

\lead{Kernel memory management}
MGLRU~\cite{mglru} supplies the generational ordering \pname{} pairs with VM activity. TMO~\cite{tmo} drives offloading from PSI; \pname{} uses free-memory velocity, shared deficit tickets, and device occupancy while observing PSI as an outcome. Unlike \texttt{zswap}~\cite{zswap} and single-slot ZRAM writeback~\cite{zram}, CLW packs cold compressed objects across 4\kib{} blocks into 256\kib{} sequential writes while preserving 4\kib{} reads. Ariadne~\cite{ariadne} adapts compression chunks for mobile relaunch; HugeScope~\cite{hugescope} guides huge-page splitting and coalescing. Linux 6.6 allocates base folios on fresh swap-cache misses~\cite{swapstate}; \pname{} preserves that 4\kib{} restore choice across 2\mib{} eviction and packed SSD writeback.

\lead{Current limitations and ongoing work}
We ran guest handoff before native reporting once per workload, so small differences may reflect run order or host variation. The prototype uses recorded gaps; live deployment requires a cancellable timer. We retained VMs with prototype control-relay errors (16/768 desktop and 6/768 browser VMs), and synthetic Java probes near capacity showed elevated OOM sensitivity. Equal-budget native ZRAM writeback baselines, matched socket-backlog stock controls, additional workload classes (such as short-lived coding and test suites), and interleaved repeats remain ongoing work.

\section{Conclusion}

Managing memory for live agent microVMs requires separating where to look for cold pages, whether pages can be discarded or must be preserved, and at what granularity each tier operates. Combining 2D host victim selection, asymmetric 2\mib{}-out / 4\kib{}-in eviction with CLW, unified pressure control, and layout-aware no-split guest handoff, \pname{} sustains hundreds of live interactive agent microVMs without smashing host huge pages.

\bibliographystyle{ACM-Reference-Format}
\bibliography{references}

\end{document}